\documentclass[journal]{IEEEtran}
\usepackage[T1]{fontenc}
\usepackage{amsmath,amssymb}
\usepackage{graphicx}
\usepackage{booktabs}
\usepackage{url}
\usepackage{xcolor}
\usepackage{tikz}
\usetikzlibrary{arrows.meta,positioning,calc,shapes.geometric}
\usepackage{cite}
\newcommand{\BDCRc}{$+5.1$}
\newcommand{\SETwo}{22.2}
\newcommand{\BDERc}{$-39.2$}
\newcommand{\BDEVthree}{$-63.1$}
\newcommand{\BDERcPchip}{$-38.5$}
\newcommand{\ELoRc}{0.009}
\newcommand{\EHiRc}{0.468}
\newcommand{\EHiVthree}{0.643}
\newcommand{\ECompRc}{12}
\newcommand{\ERatioMed}{0.62}
\newcommand{\ERatioMin}{0.48}
\newcommand{\ERatioMax}{0.70}
\newcommand{\ERatioMedVthree}{0.39}
\newcommand{\SRcTwo}{36.4}
\newcommand{\MesonMildLoss}{0.68}
\newcommand{\SEPooledTwo}{22.0}
\newcommand{\GainRcE}{39}
\newcommand{\UncPSNR}{27.07}
\newcommand{\UncMB}{759}
\newcommand{\RatioUnc}{34}
\newcommand{\NGmin}{1.0}
\newcommand{\NGmax}{6.1}
\newcommand{\EPtMB}{22.5}
\newcommand{\RPtMB}{36.7}
\newcommand{\HoldBudgetBonsai}{60}
\newcommand{\HoldBudgetTwo}{60}
\newcommand{\HoldFoldsSame}{13}
\newcommand{\HoldNRows}{2{,}964}
\newcommand{\HoldMB}{22.5}
\newcommand{\HoldLoss}{0.189}
\newcommand{\HoldMet}{8}
\newcommand{\HoldWorst}{0.51}
\newcommand{\HoldWorstScene}{bonsai}
\newcommand{\HoldOver}{2}
\newcommand{\SharePos}{29}
\newcommand{\OverMin}{170}
\newcommand{\OverMax}{213}
\newcommand{\TEncMed}{18}
\newcommand{\TDecMed}{7.4}
\newcommand{\ELoVthree}{0.006}
\newcommand{\GainCPC}{39}
\newcommand{\ERatioMinScene}{flowers}
\newcommand{\ERatioMaxScene}{playroom}
\newcommand{\ENotComp}{treehill}
\newcommand{\CSmallerRc}{7}
\newcommand{\HacRatio}{5.9}
\newcommand{\FlexReachTwo}{6}
\newcommand{\SHHighDiff}{0.03}
\newcommand{\EoNBudgets}{19}
\newcommand{\EoNEighteen}{10}
\newcommand{\DNBudgets}{17}
\newcommand{\BDEoD}{$-12.7$}
\newcommand{\BDEEo}{$-7.6$}
\newcommand{\BDEFlexNoTrain}{$-72.1$}
\newcommand{\BDEMesonNoTrain}{$-69.1$}
\newcommand{\AddEAbove}{212}
\newcommand{\TAncMin}{31}
\newcommand{\TAncMax}{183}
\newcommand{\TEEncMed}{14.3}
\newcommand{\TEEncMin}{7.0}
\newcommand{\TEEncMax}{34.1}
\newcommand{\TEDecMed}{5.4}
\newcommand{\TEDecMin}{3.1}
\newcommand{\TEDecMax}{12.4}
\newcommand{\TERuns}{39}
\newcommand{\TERatioMin}{10.2}
\newcommand{\TERatioMax}{15.0}
\newcommand{\TEImpMin}{0.9}
\newcommand{\TEImpMax}{1.9}
\newcommand{\TEImpProcMin}{6}
\newcommand{\TEImpProcMax}{12}
\newcommand{\HacOursMax}{46}
\newcommand{\HacOursMin}{13}
\newcommand{\HacWTrainMin}{31}
\newcommand{\HacWTrainMax}{50}
\newcommand{\CalCodScene}{680}
\newcommand{\CalRenScene}{681}
\newcommand{\CalCodTotal}{8{,}840}
\newcommand{\CalRenTotal}{8{,}853}
\newcommand{\RecheckRows}{1{,}196}
\newcommand{\AllocGrid}{17}
\newcommand{\VisScenes}{\emph{bonsai}, \emph{kitchen}, and \emph{room}}
\newcommand{\VisSizeDiff}{5.3}
\newcommand{\VisLossMin}{0.16}
\newcommand{\VisLossMax}{0.20}
\newcommand{\VisAncLossMin}{0.98}
\newcommand{\VisAncLossMax}{1.07}
\newcommand{\VisQRatioMin}{1.5}
\newcommand{\VisQRatioMax}{2.2}
\newcommand{\VisQLossMin}{0.06}
\newcommand{\VisQLossMax}{0.24}
\newcommand{\VisViewWorstScene}{bonsai}
\newcommand{\VisViewWorst}{0.25}
\newcommand{\VisViewWorstMeanR}{0.9}
\newcommand{\CalMinErr}{$2.8\times10^{-19}$}

\title{MERIT-GS: Measured Rate Allocation over Importance Tiers for Post-Training 3D Gaussian Splatting Compression}

\author{Mehrdad~Teratani and Toshiaki~Fujii%
\thanks{The authors are with the Department of Information and Communication Engineering, Graduate School of Engineering, Nagoya University, Nagoya, Japan (corresponding author: M. Teratani, e-mail: teratani.mehrdad.v5@f.mail.nagoya-u.ac.jp).}}

\begin{document}
\maketitle
\begin{abstract}
We present MERIT-GS (measured rate allocation over importance tiers), a codec that compresses a trained 3D Gaussian splatting (3DGS) model without any training or fine-tuning and returns a model for the standard renderer. The codec rests on three ideas. First, the rate and the rendering error of each candidate quantizer level are measured individually rather than predicted by an analytical model: offline, on a calibration set, each candidate is coded and the model is rendered with it. Second, Gaussians are ranked by their contribution to the rendered views and divided into importance tiers; each attribute group in one tier forms a coding unit. The measurements are pooled over the calibration set, and dynamic programming under an additive error model selects the levels of the coding units for each choice of pruning and position precision. For each budget, one allocation table holds the chosen pruning, position precision, and levels, and a new scene uses it without repeating the trials or the allocation search. Third, simple transforms inside the tiers and a standardized tensor coder (ISO/IEC~15938-17) code the result. On 13 public scenes, with each allocation table built from the other scenes at training poses only, MERIT-GS needs \SETwo~MB at a PSNR loss of 0.2~dB, against \SRcTwo~MB for the MPEG G-PCC Gaussian splat test model v4.0-rc1 and \UncMB~MB uncompressed. The BD-rate relative to v4.0-rc1 is \BDERc\%.
\end{abstract}


\section{Introduction}
\label{sec:intro}
\nocite{kerbl2023gaussians,bang2026mpeg,niedermayr2024compressed,fan2024lightgaussian,chen2025hacpp,sizegs,tian2025flexgaussian}

\IEEEPARstart{3}{D} Gaussian splatting (3DGS) represents a scene as a collection of anisotropic Gaussians and supports real-time novel-view rendering~\cite{kerbl2023gaussians}. A trained scene can contain millions of Gaussians, each with a position, a shape, an opacity, and a view-dependent color; the official checkpoints of the 13 scenes used in this paper average \UncMB~MB. Storing and transmitting such models motivates a codec that starts from a trained checkpoint and returns a model for the standard renderer. This use case is also the subject of MPEG's exploration of Gaussian splat coding~\cite{bang2026mpeg}.

\begin{figure}[t]
\centering
\includegraphics[width=\columnwidth]{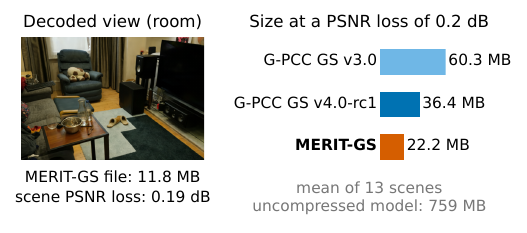}
\caption{MERIT-GS at a glance. Left: a test view of one scene, rendered from the model that the decoder returns. Right: mean size of the 13 scenes at a PSNR loss of 0.2~dB for MERIT-GS and for two releases of the G-PCC GS test model~\cite{tmc13gs}, read from the mean curves of Fig.~\ref{fig:rd}; the PSNR loss is relative to the uncompressed model. Section~\ref{sec:exp} compares with other coders.}
\label{fig:teaser}
\end{figure}

\begin{table}[!t]
\caption{Main result: mean size of the 13 scenes at fixed PSNR losses, and BD-rate of MERIT-GS relative to the two G-PCC GS releases. For each scene, MERIT-GS builds the allocation table from measurements at training poses of the other 12 scenes. The curves of the two releases include rate points that we added (Appendix~\ref{app:protocol}). The first row is the size of the uncompressed checkpoints, at zero loss. $\le$: the smallest measured point already has a lower loss. A dash: no value in the measured range. Smaller: number of scenes on which MERIT-GS is smaller at 0.2~dB on the individual scene curves (of 13 for v3.0, of 12 for rc1). Lower sizes and negative BD-rates are better.}
\label{tab:headline}
\centering\footnotesize
\setlength{\tabcolsep}{2.4pt}%
\begin{tabular}{@{}lrrrr@{\hspace{5pt}}rr@{\hspace{5pt}}c@{}}
\toprule
 & \multicolumn{4}{c}{Size [MB] at loss [dB]} & \multicolumn{2}{c}{BD-rate [\%]} & Smaller \\
\cmidrule(lr){2-5}\cmidrule(lr){6-7}
Configuration & 0.1 & 0.2 & 0.3 & 0.5 & v3.0 & rc1 & v3.0/rc1 \\
\midrule
Uncompressed 3DGS~\cite{kerbl2023gaussians} & \multicolumn{4}{c}{759} & -- & -- & -- \\
G-PCC GS v3.0~\cite{tmc13gs} & 72.9 & 60.3 & 54.3 & 46.7 & -- & -- & -- \\
G-PCC GS v4.0-rc1~\cite{tmc13gs} & 44.0 & 36.4 & 32.6 & $\le$28.4 & -- & -- & -- \\
FlexGaussian~\cite{tian2025flexgaussian} & -- & -- & 74.5 & 61.7 & -- & -- & -- \\
\midrule
\textbf{MERIT-GS} & 26.2 & 22.2 & 20.0 & 17.4 & $-63.1$ & $-39.2$ & 13/12 \\
\bottomrule
\end{tabular}

\end{table}

\begin{figure*}[t]
\centering
\begin{tikzpicture}[
  font=\footnotesize, >={Stealth[length=2mm]},
  box/.style={draw=black!70, rounded corners=1.5pt, fill=#1, align=center, minimum height=10.5mm, inner sep=2pt, text width=20.6mm},
  box/.default=white,
  lab/.style={font=\footnotesize\bfseries, anchor=west},
  arr/.style={->, thick, draw=black!75}]
\definecolor{ours}{HTML}{D55E00}\definecolor{oursl}{HTML}{FBE3D2}\definecolor{off}{HTML}{0072B2}\definecolor{offl}{HTML}{DCEBF6}
\node[lab, text=off] at (-0.25,1.5) {Offline, once: calibration on training views};
\node[box=offl] (s1) at (1.2,0.5) {Calibration scenes\\(trained 3DGS)};
\node[box=offl, right=3.5mm of s1] (s2) {Quantize one\\(tier, group)\\at one level};
\node[box=offl, right=3.5mm of s2] (s3) {NNC coding:\\measured rate $R$};
\node[box=offl, right=3.5mm of s3] (s4) {Render:\\measured error $D$};
\node[box=offl, right=3.5mm of s4] (s5) {Dynamic program\\$\min\sum D$\\s.t. $\sum R\le B'$};
\node[box=oursl, draw=ours, very thick, right=3.5mm of s5, text width=44.7mm] (s6) {\textbf{Allocation table} for budget $B$:\\deleted tiers, grid precision,\\one level per (tier, group)};
\foreach \a/\b in {s1/s2,s2/s3,s3/s4,s4/s5,s5/s6} \draw[arr] (\a) -- (\b);
\node[lab, text=ours] at (-0.25,-0.75) {Encoder, per scene: no training};
\node[box] (e1) at (1.2,-1.75) {Trained 3DGS\\model,\\training poses};
\node[box, right=3.5mm of e1] (e2) {Importance\\scores,\\six tiers};
\node[box, right=3.5mm of e2] (e3) {Delete tiers;\\grid positions,\\Hilbert order};
\node[box, right=3.5mm of e3] (e4) {Transform in each tier (KLT, smallest three)};
\node[box=oursl, right=3.5mm of e4] (e5) {Quantize at\\the levels of\\the table};
\node[box, right=3.5mm of e5] (e6) {NNC\\(DeepCABAC),\\one file};
\node[box, fill=black!8, right=3.5mm of e6] (e7) {\textbf{Decoder}\\$\rightarrow$ standard\\3DGS model};
\foreach \a/\b in {e1/e2,e2/e3,e3/e4,e4/e5,e5/e6,e6/e7} \draw[arr] (\a) -- (\b);
\draw[arr, draw=ours, dashed] (s6.south) to[out=-90,in=90] (e5.north);
\draw[arr, draw=ours, dashed] (s6.south west) to[out=-150,in=60] (e3.north east);
\end{tikzpicture}
\caption{Overview of MERIT-GS. Offline, we pool the measured rates and rendering errors of the candidates across the calibration set. The dynamic program selects levels for each geometry option under the additive model. We keep one allocation table per budget. The encoder ranks the Gaussians of a new scene, applies the table, and codes the streams with NNC. The decoder reconstructs standard 3DGS attributes. Neither stage trains or fine-tunes the model.}
\label{fig:pipeline}
\end{figure*}
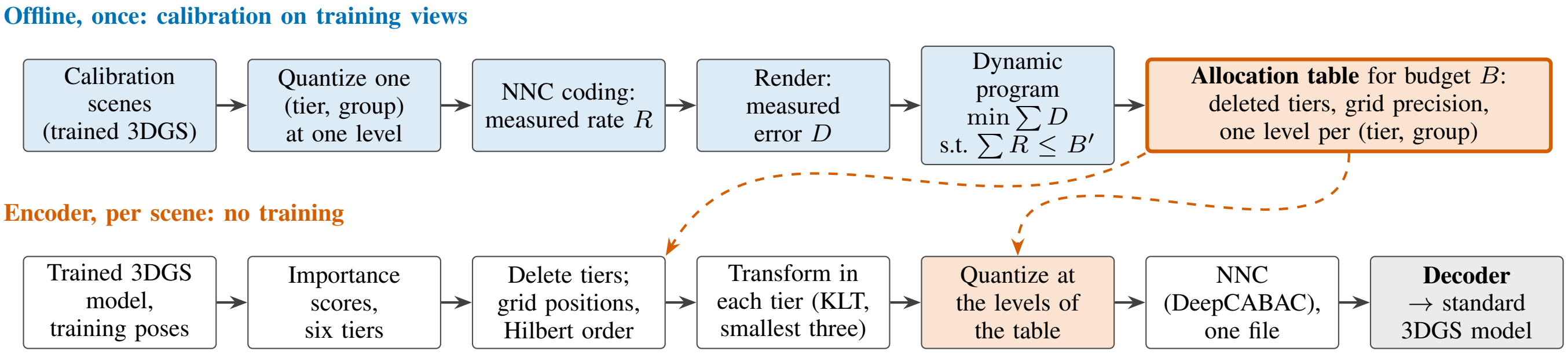

Many compression methods train or fine-tune the representation together with the codec~\cite{niedermayr2024compressed,fan2024lightgaussian,chen2025hacpp}. They reach small sizes, but they need the training images and an optimization for each scene, and several of them change the representation that the renderer must support. A post-training codec serves a different purpose: it takes a model that already exists, needs no further training, and can act as an interchange format between tools that produce and consume standard 3DGS models. This paper asks how far such a codec can go without any training (Fig.~\ref{fig:teaser}, Table~\ref{tab:headline}).

The design follows two simple observations. First, the attributes of a Gaussian are not equally sensitive: the same relative quantization error in a position, an opacity, or a color coefficient changes the rendered image very differently, and the attributes also cost different numbers of bits. Second, the Gaussians themselves are not equally important: their contributions to the rendered images differ widely, and many of them can be removed at a small loss~\cite{fan2024lightgaussian,hanson2025pup}. A codec should therefore decide \emph{jointly} how many Gaussians to keep, how precisely to place them, and how finely to quantize each attribute group in each tier.

MERIT-GS makes this decision from measured candidate costs rather than from predicted ones (Fig.~\ref{fig:pipeline}). Its three key ideas are:
\begin{itemize}
\item \textbf{Measured allocation.} For each scene in the calibration set, we code each candidate and measure its effect on renders at training poses. We pool the measurements before choosing the levels. New scenes reuse the allocation table for the chosen budget.
\item \textbf{Importance tiers.} Gaussians are ranked by their contribution to the rendered views and divided into six tiers. We compare choices of pruning and position precision. For each choice, dynamic programming selects the levels of all retained coding units together.
\item \textbf{Simple transforms and a standard coder.} Inside each tier, color coefficients are decorrelated by a Karhunen--Lo\`eve transform and rotations are stored by three components. All streams are coded with Neural Network Coding (NNC, ISO/IEC~15938-17), and the decoder returns a standard model.
\end{itemize}

The three ideas form one chain. One attribute group in one tier forms a coding unit. During offline calibration, we quantize one coding unit at a time. At each level we code the unit and render the perturbed model to measure rate and distortion. We pool these measurements across scenes before allocation. For each budget and geometry option, we update the scene weights between passes of the dynamic program (Appendix~\ref{app:pool}). The allocation table stores the option with the highest predicted mean PSNR and the levels selected for it. For a new scene, the encoder ranks the Gaussians, forms the tiers, and applies the table without repeating the candidate trials. Calibration in this sense does not measure the new scene. For fixed geometry and scene weights, the dynamic program minimizes an additive distortion model on a rate grid. We compare the prediction with the joint rendering error in Table~\ref{tab:additive}.

We evaluate the codec on 13 public scenes under a strict protocol: no test image is used by the encoder, and the allocation table of each scene is built from the other 12 scenes only. Under this protocol, MERIT-GS needs \SETwo~MB at a PSNR loss of 0.2~dB, where the G-PCC Gaussian splat test model release v4.0-rc1 needs \SRcTwo~MB (Fig.~\ref{fig:teaser}, Table~\ref{tab:headline}); its BD-rate is \BDERc\% relative to v4.0-rc1 and \BDEVthree\% relative to release v3.0. We also compare with published post-training coders and with methods of other classes, compare successive codec configurations, and test how well a rate budget chosen in advance meets a quality target on a new scene. Details of the method and of the protocol are given in the appendices.

\section{Related Work}
\label{sec:related}
\textbf{Compression of trained Gaussians.}
Several methods compress a trained model by pruning, transforming, and quantizing its attributes. Compressed 3DGS~\cite{niedermayr2024compressed} clusters attributes according to rendering sensitivity and then fine-tunes the model before Morton-ordered entropy coding. LightGaussian~\cite{fan2024lightgaussian} combines importance pruning with recovery, SH distillation, and quantization, and PUP 3D-GS~\cite{hanson2025pup} removes Gaussians by a second-order score in a prune-and-refine pipeline. MesonGS~\cite{xie2024mesongs} and POTR~\cite{ramlot2026potr} operate after training: MesonGS applies attribute transforms and block quantization, and POTR measures the removal effect of each splat and recomputes SH coefficients to reduce their entropy. Our codec also operates after training. It differs in that every precision, the number of retained Gaussians, and the position precision follow from one allocation over measured rates and rendering errors, and in that it has no recovery stage.

\textbf{Size-constrained compression.}
A second group selects mixed precision under a size or quality target for each scene. SizeGS~\cite{sizegs} solves a mixed-precision allocation by integer programming with calibrated size and quality estimators. FlexGaussian~\cite{tian2025flexgaussian} profiles channels in isolation, selects between INT4 and INT8, and adjusts pruning to a quality target. MesonGS++~\cite{xie2026mesongsplus} jointly searches the retained fraction and group precision under a storage budget. We instead measure NNC bitstream lengths and rendering errors once over a range of levels on a calibration set, and use the resulting allocation table for each budget on new scenes.

\textbf{Learned and retrained representations.}
HAC++~\cite{chen2025hacpp} learns a compact anchor-based scene representation with context modeling, starting from the images. FCGS~\cite{chen2025fcgs} uses a learned feed-forward compressor and requires no optimization at compression time. Our codec uses the classical discrete allocation formulation~\cite{shoham1988efficient} with a standard tensor coding tool~\cite{nnc2024,wiedemann2020deepcabac} and reconstructs explicit Gaussian attributes.

\textbf{Standardization.}
MPEG explores the coding of Gaussian splats, among others with its geometry-based point cloud coding technology~\cite{bang2026mpeg}, and has released test model software for it~\cite{tmc13gs}. We use two releases of this software as anchors, since they address the same task: a trained model is the encoder input and a standard model is the decoder output.

\section{Method}
\label{sec:method}
The encoder takes a trained model and its training camera poses; it never uses the photographs. The decoder reads one file and returns a standard 3DGS model. A degree-three model stores 59 values per Gaussian~\cite{kerbl2023gaussians}: three position coordinates, three scales, four rotation components, one opacity, and 48 spherical harmonic (SH) color coefficients. This section explains the three ideas of the codec; the exact settings, candidate sets, and file layout are given in Appendix~\ref{app:method}.

\subsection{Measured rate--distortion allocation}
\label{sec:measure}
\label{sec:allocation}
We choose a level $k$ for each coding unit $g$. In the complete codec, a coding unit is one attribute group in one tier. Appendix~\ref{app:method} writes the tier and group indices separately. The quantizer step is relative to the spread of the values in the coding unit,
\begin{equation}
\delta_g(k)=\sigma_g\,2^{1-k/2},
\label{eq:step}
\end{equation}
where $\sigma_g$ measures the spread within the coding unit (Appendix~\ref{app:method}); a higher level is a finer step. Because the step is relative, the same level gives a comparable precision in every scene.

\textbf{Measuring the candidates.} The rate and the distortion of each candidate are measured individually, not predicted by an analytical model; only their combination is modeled, as explained below. We measure each candidate once, offline. In scene $s$ of the calibration set, we quantize only coding unit $g$ at level $k$ and record its coded length, including its side information, in bits per Gaussian of the unpruned model, $R_{s,g}(k)$. We render the perturbed and original models at the same training poses and record the mean squared pixel difference $D_{s,g}(k)$. No photograph is needed: the reference is the trained model itself. We average the rates over scenes to obtain $R_g(k)$. We sum the errors with scene weights to obtain $D_g(k)$ for each pass (Appendix~\ref{app:pool}). The weights account for differences in scene distortion when targeting mean PSNR. No allocation is computed for a single scene and then averaged. In each leave-one-scene-out fold, the other 12 scenes form the calibration set (Sec.~\ref{sec:protocol}).

\textbf{Allocation by dynamic programming.} For a fixed choice of pruning and position precision (a \emph{geometry option}, Sec.~\ref{sec:tiers}) and fixed scene weights, let $B$ be the budget in bits per Gaussian and $B'\le B$ the part of it that remains for the coding units after the position bits. We minimize the pooled additive distortion under this budget,
\begin{equation}
\min_{k_g}\ \sum_{g}D_g(k_g)
\quad \text{subject to}\quad
\sum_{g}R_g(k_g)\le B' .
\label{eq:allocate}
\end{equation}
Eq.~\eqref{eq:allocate} is an additive model of the allocation. We add the measured rate costs of the selected coding units. The lengths of independently coded tensors add: each attribute column or KLT component has its own NNC stream with fresh context models. The measured candidate lengths estimate the lengths at the selected geometry and on a new scene. We approximate the joint mean squared error by the sum of the isolated mean squared errors. For small perturbations, the rendered changes can be nearly linear. Their squared errors add only if the cross terms sum to zero. Rasterization and alpha compositing can introduce further interactions. With these costs, the problem is a multiple-choice knapsack~\cite{shoham1988efficient}: one level must be chosen for each coding unit. With up to 42 coding units and 14 to 17 candidate levels each, the combinations cannot be enumerated. Different choices for later coding units can leave the same budget for the first units. The dynamic program computes the minimum modeled distortion for each such prefix and budget once per pass and reuses it. The minimum is exact for this fixed model on the rounded rate grid. Unlike a Lagrangian search, the dynamic program can also select achievable rate--distortion points above the lower convex envelope. Each pass returns a vector of levels for the given geometry option. After comparing options, we store the chosen geometry and levels in an \emph{allocation table} for the budget. A new scene needs no allocation search. For the complete codec, the median ratio of joint to predicted error on the calibration views is about a fifth above one overall and close to one above 100 bits per Gaussian (Table~\ref{tab:additive}).

\subsection{Importance tiers}
\label{sec:geometry}
\label{sec:tiers}
\textbf{Ranking the Gaussians.} We score Gaussian $i$ by its accumulated squared contribution to the pixels of the training views,
\begin{equation}
s_i=\sum_{v,u}\big(\alpha_i(v,u)\,T_i(v,u)\big)^2,
\label{eq:score}
\end{equation}
where $v$ is a view, $u$ a pixel, $\alpha_i$ the effective opacity of the Gaussian at that pixel, and $T_i$ the transmittance in front of it. The score is accumulated in one pass of the standard rasterizer over the training cameras. Low transmittance reduces the contribution of an occluded Gaussian at that pixel. We give all training views equal weight.

\textbf{Tiers and joint decisions.} The Gaussians are sorted by score and divided into six \emph{importance tiers}, holding 10, 15, 20, 20, 20, and 15\% of them, from the most to the least important. The 56 non-position values form seven groups: SH degree 0, 1, 2, and 3, scale, rotation, and opacity. Each pair of a tier and a group is one coding unit with its own level. The allocation table records three choices:
\begin{itemize}
\item how many of the least important tiers to delete (0 to 3, which keeps 100, 85, 65, or 45\% of the Gaussians);
\item the precision of the position grid (14 to 18 bits per axis);
\item one quantizer level for each of the up to 42 coding units of the remaining tiers.
\end{itemize}
Pruning and precision are thus chosen by one rate--distortion decision. For each geometry option, we subtract its position rate from the budget. In each pass, one dynamic program selects levels jointly for all coding units in the retained tiers, not one per tier. We keep the option with the highest predicted mean PSNR (Appendix~\ref{app:method}). The same attribute group has separate rate and error measurements in each tier. A finer level can reduce the error at a higher rate, so the choice depends on both costs and the available budget. Table~\ref{tab:alloc} in Appendix~\ref{app:method} shows an example allocation table: the levels fall from the most important tier to the least important one, fastest for the higher-order SH coefficients, while scale, rotation, and opacity keep fine steps. Because an allocation table refers to tiers by rank and to steps by relative precision, it applies to scenes outside the calibration set.

\subsection{Transforms and coding}
\label{sec:transform}
\textbf{Positions} are placed on an integer grid of the chosen precision, ordered along a 3D Hilbert curve, and coded without loss as differences of successive grid points; the grid is the only source of position error. All other attributes follow the same order.

\textbf{Color.} The SH coefficients of one group are correlated across color channels and coefficients. Inside each tier, we decorrelate each SH group with a Karhunen--Lo\`eve transform (KLT): with $V$ the eigenvectors of the covariance of the group in that tier and $\mu$ its mean,
\begin{equation}
y=V^{\mathsf T}(x-\mu),\qquad \hat x=V\hat y+\mu ,
\label{eq:klt}
\end{equation}
and the coefficients $y$ are quantized with one common step. The basis and the means are sent as side information. For each SH degree, all Gaussians in a tier share one basis, unlike a transform adapted to each image block, so its cost is spread over the whole tier.

\textbf{Rotation.} A rotation quaternion is normalized, the component of largest magnitude is dropped and its index sent, and the decoder restores it from the other three, since a unit quaternion has length one.

\textbf{Entropy coding.} All quantized streams are coded with Neural Network Coding (NNC), ISO/IEC~15938-17~\cite{nnc2024,wiedemann2020deepcabac}, using its open-source implementation~\cite{becking2023nncodec}, with context-adaptive arithmetic coding and, except for the position differences, dependent quantization. NNC was designed to code the weight tensors of a neural network, one tensor at a time: it quantizes each tensor with its own step and codes the levels with context-adaptive arithmetic coding, but it performs no prediction or transform across values. We use it as follows. A trained model is a table with one row per Gaussian and one column per stored value. The tiers divide this table by rows and the attribute groups by columns, so each coding unit is one block of it. Each column of a block, or each KLT component, is given to NNC as one tensor, with the rows in Hilbert order. This fits the allocation in two ways. NNC takes one step per tensor, which is what the level of the allocation table sets, and it codes every tensor independently, which is why the rates of the coding units add in Eq.~\eqref{eq:allocate}. Because NNC applies no prediction or transform, the KLT and the ordering come before it: within a tier, Hilbert order tends to bring nearby Gaussians together in the sequence seen by the context coder. One file holds the model; the decoder reads only this file, inverts the transforms, and writes a model for the unmodified 3DGS renderer. The allocation tables are needed only by the encoder.

\section{Experiments}
\label{sec:exp}

\subsection{Setup}
\label{sec:protocol}
\textbf{Scenes and metrics.} We code the official 3DGS checkpoints~\cite{kerbl2023gaussians} of 13 public scenes: nine from Mip-NeRF 360~\cite{barron2022mipnerf360}, two from Tanks and Temples~\cite{knapitsch2017tanks}, and two from Deep Blending~\cite{hedman2018deep}. They hold \NGmin{} to \NGmax{} million Gaussians and average \UncMB~MB. Every eighth photograph is held out for testing. We report the \emph{PSNR loss}: the PSNR of the uncompressed checkpoint minus the PSNR of the decoded model on the same test views (mean uncompressed PSNR: \UncPSNR~dB). SSIM and LPIPS are given in Appendix~\ref{app:results}.

\textbf{A strict protocol.} The MERIT-GS encoder never sees a test image: all calibration measurements and importance scores use training poses only. In addition, the allocation table that MERIT-GS uses for each scene is built from the other 12 scenes (leave-one-scene-out), so nothing of the coded scene enters its own allocation table. This is repeated for each of the 13 scenes, so that every scene is a test scene once and never part of its own calibration set. The earlier configurations of Sec.~\ref{sec:chain} serve only as points of comparison; Appendix~\ref{app:protocol} states how their operating points are selected. We report sizes in decimal megabytes. We count the coded streams and side information for MERIT-GS and use file sizes for the anchors and baselines (Appendix~\ref{app:protocol}). Curves are 13-scene means, and the BD-rate is computed in log size over the common loss interval of two curves. Appendix~\ref{app:protocol} gives all details.

\textbf{Anchors and baselines.} As anchors we use the MPEG G-PCC Gaussian splat test model~\cite{bang2026mpeg,tmc13gs}, releases v3.0 and v4.0-rc1, on the same checkpoints; this is the same task, with a trained model as input and a standard model as output. We also run two published post-training coders with their released code, MesonGS~\cite{xie2024mesongs} (without its fine-tuning stage) and FlexGaussian~\cite{tian2025flexgaussian}, and, for context, two methods of other classes: Compressed 3DGS~\cite{niedermayr2024compressed}, which fine-tunes the model, and HAC++~\cite{chen2025hacpp}, which trains its own representation from the photographs.

\subsection{Main results}
\label{sec:rd}
\begin{figure*}[t]
\centering
\includegraphics[width=0.95\textwidth]{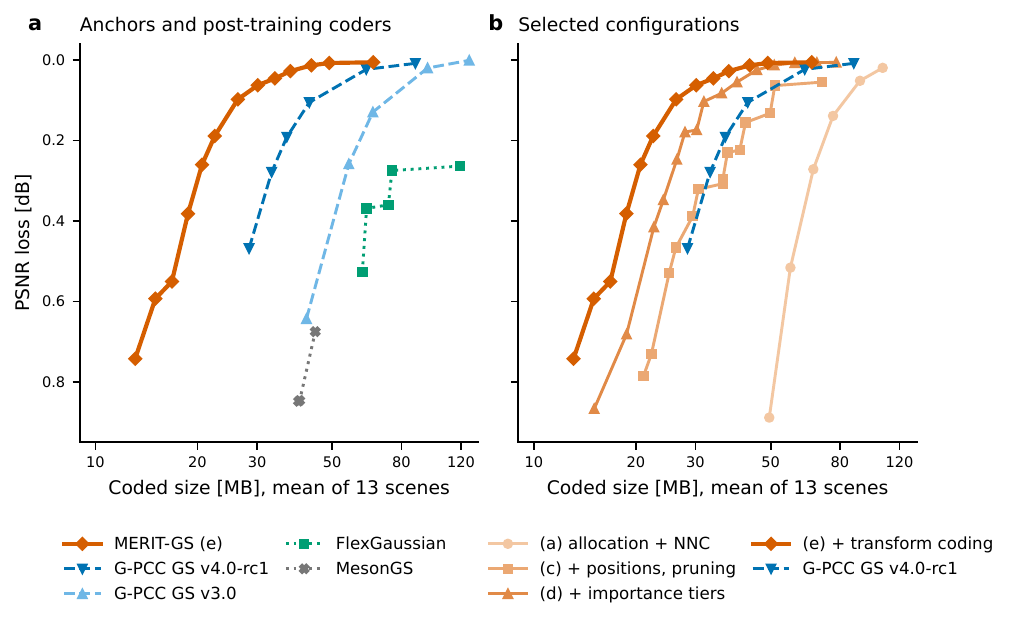}
\caption{Coded size versus PSNR loss from the uncompressed checkpoint, 13-scene mean curves; the loss axis is inverted, so up and left are better. (a)~MERIT-GS, the two G-PCC GS releases~\cite{tmc13gs}, including the rate points that we added (Appendix~\ref{app:protocol}), and two post-training coders, FlexGaussian~\cite{tian2025flexgaussian} and MesonGS~\cite{xie2024mesongs} (without its fine-tuning stage). (b)~Configurations (a), (c), (d), and (e) of Table~\ref{tab:chain}, with G-PCC GS v4.0-rc1 for reference. The loss axis ends at 0.95~dB; points of our configurations and of MesonGS with a larger loss are not shown.}
\label{fig:rd}
\end{figure*}

Table~\ref{tab:headline} and Fig.~\ref{fig:rd}a give the main result. At a PSNR loss of 0.2~dB, MERIT-GS is \GainRcE\% smaller than release v4.0-rc1 and \RatioUnc{} times smaller than the uncompressed checkpoints. Its BD-rate is \BDERc\% relative to v4.0-rc1 and \BDEVthree\% relative to v3.0.

\begin{figure}[t]
\centering
\includegraphics[width=\columnwidth]{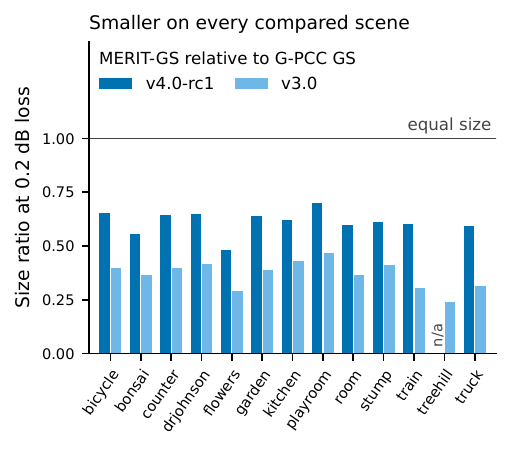}
\caption{Size of MERIT-GS divided by the size of each G-PCC GS release~\cite{tmc13gs} at a PSNR loss of 0.2~dB, on each scene's own curve. On \emph{treehill}, the measured points of v4.0-rc1 do not include 0.2~dB (n/a).}
\label{fig:ratio}
\end{figure}

The gain holds on every scene where both curves reach the target (Fig.~\ref{fig:ratio}). At 0.2~dB on each scene's own curve, MERIT-GS is smaller than v4.0-rc1 on all \ECompRc{} scenes where both curves reach this loss, with a median size ratio of \ERatioMed{}, and smaller than v3.0 on all 13 scenes. SSIM and LPIPS agree with PSNR (Appendix~\ref{app:results}). For comparison, when we build an allocation table for each budget from all 13 scenes, the size at 0.2~dB is \SEPooledTwo~MB instead of \SETwo~MB.

\begin{table}[t]
\caption{Other codecs on the same 13 scenes and views: a mean point of each, the size of MERIT-GS at the same PSNR loss, and the ratio of the two sizes (above 1: MERIT-GS is smaller). dB is the PSNR loss. $^{\dagger}$Point read from the mean curve of the method by interpolation between its measured points; the other points are measured settings. Images: whether the method uses the training images, for fine-tuning of the trained model or for training its own representation. The BD-rate is that of MERIT-GS relative to the method over the loss interval that the two mean curves share (0.26 to 0.53~dB for FlexGaussian, 0.68 to 1.07~dB for MesonGS); it is given for the two methods that use no images. For the two methods that use the images, the ratio is given for context only. $^{a}$Without its fine-tuning stage; the point is its mildest setting.}
\label{tab:other}
\centering\footnotesize
\setlength{\tabcolsep}{2.6pt}%
\begin{tabular}{@{}llrrrrr@{}}
\toprule
 & & \multicolumn{2}{c}{Point of the method} & \multicolumn{2}{c}{MERIT-GS} & \\
\cmidrule(lr){3-4}\cmidrule(lr){5-6}
Method & Images & MB & dB & MB & Ratio & BD-rate \\
\midrule
FlexGaussian$^{\dagger}$~\cite{tian2025flexgaussian} & no & 74.5 & 0.30 & 20.0 & 3.72 & $-72.2$\% \\
 &  & 61.7 & 0.50 & 17.4 & 3.55 &  \\
MesonGS$^{a}$~\cite{xie2024mesongs} & no & 44.6 & 0.68 & 13.9 & 3.20 & $-68.9$\% \\
\midrule
Compr.\ 3DGS~\cite{niedermayr2024compressed} & tuning & 26.8 & 0.28 & 20.3 & 1.32 & -- \\
 &  & 27.8 & 0.24 & 21.0 & 1.32 &  \\
\midrule
HAC++$^{\dagger}$~\cite{chen2025hacpp} & training & 4.3 & 0.10 & 26.2 & 0.16 & -- \\
 &  & 3.8 & 0.20 & 22.2 & 0.17 &  \\
\bottomrule
\end{tabular}

\end{table}

Table~\ref{tab:other} compares with the other codecs. On the tested parameter grids, MERIT-GS is more than three times smaller than both post-training baselines. FlexGaussian reaches a loss of 0.2~dB on \FlexReachTwo{} of the 13 scenes, and MesonGS without fine-tuning does not come below a mean loss of \MesonMildLoss~dB.

\subsection{Visual comparison}
\label{sec:visual}
\begin{figure*}[t]
\centering
\includegraphics[width=0.99\textwidth]{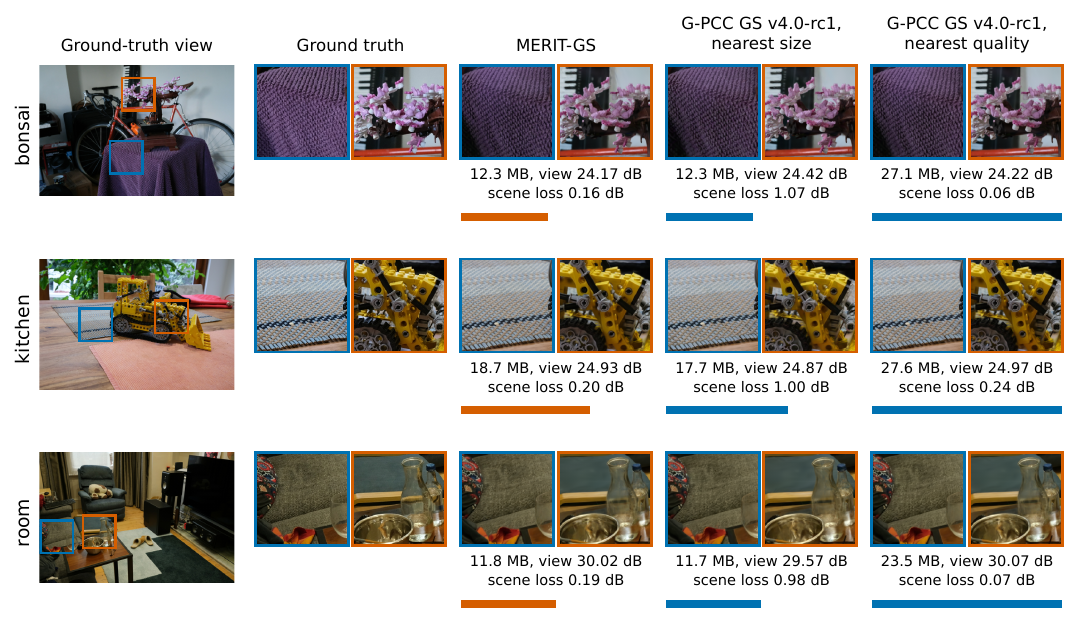}
\caption{First test view of the three scenes on which the MERIT-GS file and the measured point of G-PCC GS v4.0-rc1~\cite{tmc13gs} nearest in size are closest in size. The two crops of each scene were chosen from the ground-truth image, by its gradient energy, before any method was rendered. For each coder: the file size, the PSNR of the shown view, and the mean PSNR loss of the scene over all its test views. ``Nearest quality'' is the measured anchor point nearest in PSNR loss to the MERIT-GS point. The bar under each coder is its file size, on one scale per scene.}
\label{fig:visual}
\end{figure*}

Figure~\ref{fig:visual} shows decoded images; the scenes, view, crops, and anchor points were fixed by rule before rendering (Appendix~\ref{app:protocol}). At nearly equal size, MERIT-GS loses \VisLossMin{} to \VisLossMax~dB on these scenes and the anchor \VisAncLossMin{} to \VisAncLossMax~dB; anchor points of similar quality are \VisQRatioMin{} to \VisQRatioMax{} times larger. In the crops, all decoded images differ from the photograph mainly by the blur of the trained model itself.

\subsection{Contribution of each idea}
\label{sec:chain}
\label{sec:ablation}
We compare successive configurations of the codec: (a)~the measured allocation with NNC on all 59 values; (b)~positions on the Hilbert-ordered grid; (c)~pruning with fixed retained fractions; (d)~allocation over importance tiers, which moves the pruning into the allocation; and (e)~MERIT-GS, which adds the transforms and lets the allocation choose the grid precision. A control (c$'$) replaces the measured levels of (c) by one common level.

\begin{table}[t]
\caption{Contribution of each idea: mean size at a PSNR loss of 0.2~dB before and after it is added, the saving, and the BD-rate of the configuration with the idea relative to the one without it. $^{*}$Control: (c$'$) is (c) with one common level in place of the measured levels. (e$^{\circ}$) is (e) with the position grid forced as in (d). $^{\ddagger}$(d) also moves the pruning into the allocation. Each BD-rate is over the whole common loss interval of its pair, which ends at 0.96~dB in the first two rows, at 1.67~dB in the next two, and at 4.1 and 5.1~dB in the last two. The savings are computed from the unrounded sizes.}
\label{tab:chain}
\centering\footnotesize
\setlength{\tabcolsep}{4pt}%
\begin{tabular}{@{}llccr@{}}
\toprule
Added tool & Step & Size at 0.2~dB [MB] & Saving & BD-rate \\
\midrule
Grid positions & (a)$\,\to\,$(b) & 71.8 $\to$ 56.2 & 22\% & $-25.7$\% \\
Pruning & (b)$\,\to\,$(c) & 56.2 $\to$ 41.1 & 27\% & $-36.7$\% \\
\midrule
Measured levels$^{*}$ & (c$'$)$\,\to\,$(c) & 66.8 $\to$ 41.1 & 39\% & $-45.6$\% \\
\midrule
Tiers$^{\ddagger}$ & (c)$\,\to\,$(d) & 41.1 $\to$ 27.5 & 33\% & $-23.3$\% \\
Transforms & (d)$\,\to\,$(e$^{\circ}$) & 27.5 $\to$ 22.6 & 18\% & $-12.7$\% \\
Grid choice & (e$^{\circ}$)$\,\to\,$(e) & 22.6 $\to$ 22.2 & 2\% & $-7.6$\% \\
\bottomrule
\end{tabular}

\end{table}

Table~\ref{tab:chain} and Fig.~\ref{fig:rd}b show the result. At 0.2~dB, (c) saves \GainCPC\% in size over (c$'$) by using levels selected per attribute in place of one common level. With grid positions and pruning, configuration (c) is close to the anchor (BD-rate \BDCRc\% relative to v4.0-rc1). The gain beyond the anchor comes from the importance tiers and the transforms: relative to v4.0-rc1, the BD-rate is $-24.2$\% with the tiers (d) and \BDERc\% for the complete codec (e). The free choice of the grid adds little at losses below 2~dB (Appendix~\ref{app:results}). Appendix~\ref{app:results} gives the full table of configurations and two further studies: an SH-only study, which shows that the measured allocation helps most at low rates and that entropy coding roughly doubles the reduction of the SH payload, and a check of the additive distortion model, whose joint error is about a fifth above the prediction at the median.

\subsection{Choosing the budget for a new scene}
\label{sec:holdout}
An encoder that must meet a quality target on a new scene has to choose its budget in advance. We test a simple rule: for a held-out scene, we take the budget with the smallest mean size on the other 12 scenes among the budgets whose mean loss on them meets the target. We use the test-view losses of the other scenes to select the budget. We use no image of the held-out scene.

\begin{table}[t]
\caption{Budget chosen on the other 12 scenes for a target loss: achieved mean size and loss over the 13 held-out scenes, number of scenes that meet the target, and largest excess over the target.}
\label{tab:holdout}
\centering\footnotesize
\begin{tabular}{@{}crrcl@{}}
\toprule
Target & Mean size & Mean loss & Target & Largest \\
{[dB]} & {[MB]} & {[dB]} & met & excess \\
\midrule
0.1 & 28.7 & 0.092 & 9 of 13 & 0.21~dB (\emph{kitchen}) \\
0.2 & 22.5 & 0.189 & 8 of 13 & 0.31~dB (\emph{bonsai}) \\
0.3 & 20.6 & 0.260 & 10 of 13 & 0.47~dB (\emph{bonsai}) \\
0.5 & 18.3 & 0.465 & 9 of 13 & 0.91~dB (\emph{bonsai}) \\
\bottomrule
\end{tabular}

\end{table}

On average the rule meets the target: for 0.2~dB, the achieved means are \HoldMB~MB and \HoldLoss~dB (Table~\ref{tab:holdout}). On individual scenes it often does not: the target is met on \HoldMet{} of 13 scenes, and the largest misses are on the indoor scenes \emph{bonsai} and \emph{kitchen}, whose own curves need a larger budget. One budget for all scenes thus controls the mean quality but not the quality of every scene.

\subsection{Methods of other classes and complexity}
\label{sec:classes}
\label{sec:complexity}
\begin{figure}[t]
\centering
\includegraphics[width=\columnwidth]{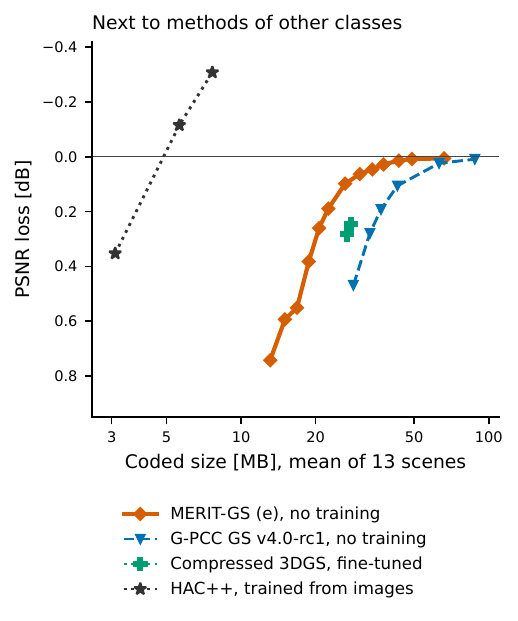}
\caption{MERIT-GS and G-PCC GS v4.0-rc1~\cite{tmc13gs}, which code a trained model without training, next to Compressed 3DGS~\cite{niedermayr2024compressed}, which fine-tunes the model, and HAC++~\cite{chen2025hacpp}, which trains its own representation from the images. 13-scene mean curves; a negative loss is a PSNR above that of the uncompressed checkpoint.}
\label{fig:classes}
\end{figure}

\begin{table}[t]
\caption{Time per scene to produce and to decode a bitstream: range over the scenes.}
\label{tab:time}
\centering\footnotesize
\setlength{\tabcolsep}{4pt}%
\begin{tabular}{@{}lccc@{}}
\toprule
Method & Training & Encoding & Decoding \\
\midrule
\textbf{MERIT-GS}$^{a}$, 13 scenes & none & 13--46~s$^{c}$ & 3.1--12.4~s \\
\textbf{MERIT-GS}$^{a}$, 3 scenes$^{d}$ & none & 13--46~s$^{c}$ & 3.1--12.2~s \\
G-PCC GS v4.0-rc1$^{a}$, 3 scenes$^{d}$ & none & 8--53~s & 31--183~s \\
\midrule
HAC++$^{b}$, 3 scenes$^{d}$ & 31--50~min & 2.3--10.6~s & 3.6--24.3~s \\
\bottomrule
\end{tabular}

\vspace{3pt}
\parbox{\columnwidth}{\scriptsize $^{a}$Workstation (Intel Core Ultra~9 285K, NVIDIA RTX~5080), medians of three runs. MERIT-GS encodes with six CPU processes and decodes with one; G-PCC GS runs in one thread.
$^{b}$Same workstation, two rate settings per scene ($\lambda = 0.008$ and $0.024$). Training is a single run. Encoding and decoding run in a new process each; the times are medians of three runs after one warm-up run, so that the one-time compilation of GPU code is excluded. HAC++ also needs the training images.
$^{c}$Importance scores (whole process, on the GPU) and CPU encoding together.
$^{d}$bicycle, room, and train.
All times are measured on the same machine.}
\end{table}

Methods that use the photographs answer a different need (Fig.~\ref{fig:classes}, Table~\ref{tab:other}). HAC++ is much smaller, by a factor of \HacRatio{} at 0.2~dB, but it needs the images, a full training for each scene, and a decoder for its own representation. MERIT-GS converts an existing model without training and returns a standard model. The cost differs accordingly (Table~\ref{tab:time}): on the same workstation, MERIT-GS produces the bitstream in \HacOursMin{} to \HacOursMax~s, while HAC++ trains for \HacWTrainMin{} to \HacWTrainMax~min per scene; both decode in seconds. MERIT-GS decodes \TERatioMin{} to \TERatioMax{} times faster than the single-threaded G-PCC GS anchor. We measure the candidates once offline. The decoder needs no allocation table.

\subsection{Limitations}
\label{sec:limit}
We evaluate 13 static real scenes. In each leave-one-scene-out fold, the other scenes form the calibration set. All results are for scenes of this kind. A single budget can miss a scene's quality target even when the mean loss meets it. The additive distortion model omits interactions between coding units. The calibration is done once on other scenes and is not adapted to the coded scene. The codec needs the training camera poses for the importance scores, although not the images. The anchors are evaluated on public scenes, which are not the MPEG test content.

\section{Conclusion}
\label{sec:conclusion}
We presented MERIT-GS, a post-training codec for 3D Gaussian splatting that selects its pruning, its position precision, and its quantizers from measured rates and measured rendering errors. We rank Gaussians into importance tiers. For each choice of pruning and position precision, the dynamic program selects levels for the retained coding units under the additive model. We keep the choice with the highest predicted mean PSNR. Transform coding inside the tiers and a standard tensor coder complete the codec. We build each allocation table of MERIT-GS using training poses of the other scenes only. The codec needs \SETwo~MB at a PSNR loss of 0.2~dB on 13 scenes, where the G-PCC GS anchor release v4.0-rc1 needs \SRcTwo~MB, and its BD-rate is \BDERc\% relative to that release and \BDEVthree\% relative to release v3.0. At 0.2~dB, it is smaller than v4.0-rc1 on all \ECompRc{} scenes where both curves reach this loss. Two elements account for this gain: the allocation over importance tiers with its joint pruning and the transform coding inside the tiers. Without them (configuration (c)), the BD-rate of the same codec relative to that release is \BDCRc\%, that is, slightly worse than the anchor; with the complete codec, it is \BDERc\%. The choice of the grid precision adds little at losses below 2~dB.

Two limits should be noted. The budget chosen from the other scenes, which is the same \HoldBudgetTwo{} bits per Gaussian in all \HoldFoldsSame{} folds, meets a target of 0.2~dB on \HoldMet{} of 13 scenes, so the mean meets the target in this experiment, but individual scenes may miss it. And HAC++, which trains its own representation from the images, is much smaller at its tested settings, at a much higher cost per scene.

\appendices
\section{Details of the method}
\label{app:method}
This appendix gives the exact settings of the codec. Section~\ref{sec:method} summarizes them.

\subsection{Quantizers and measurement}
\label{app:pool}
A degree-three 3DGS model stores 59 values per Gaussian~\cite{kerbl2023gaussians}: three position coordinates, three scales, four rotation components, one opacity, and 48 SH coefficients. In the appendices, an \emph{attribute} is one of these values. We code each attribute as stored in the checkpoint, without applying its activation. For an NNC-coded attribute, we subtract its mean and transmit the mean as a 32-bit float. For the whole-attribute configuration, the quantizer step of attribute $g$ is that of Eq.~\eqref{eq:step}, where $\sigma_g$ is the standard deviation of the attribute in the scene and $k$ is an integer level from a candidate set $\mathcal Q_g$. The encoder uses the nearest step that the NNC quantization parameter supports. Because the step is relative to $\sigma_g$, the same level specifies a comparable precision in every scene. The levels are $k=0,\dots,20$ for the SH coefficients, with the additional choice of sending only the mean, $k=0,\dots,36$ for positions, and $k=0,\dots,24$ for scale, rotation, and opacity.

We measure each candidate on a calibration set of trained models, rendered at training poses only. For a model with $N$ Gaussians, we quantize only attribute $g$ at level $k$, encode its tensor with NNC, and record the actual coded length in bytes. With $L_{s,g}(k)$ the length for calibration scene $s$, which has $N_s$ Gaussians, the rate of the candidate in bits per Gaussian and its mean over the $S$ calibration scenes are
\begin{equation}
R_{s,g}(k)=\frac{8\,L_{s,g}(k)}{N_s},\qquad R_g(k)=\frac1S\sum_{s=1}^{S}R_{s,g}(k).
\label{eq:rate}
\end{equation} To measure distortion, we render the perturbed model at the selected training poses (the calibration views) and compute the mean squared pixel difference from the original model rendered at the same poses. No photograph is needed for this measurement. The distortion of a candidate pools the per-scene errors $D_{s,g}(k)$ as
\begin{equation}
D_g(k)=\sum_s w_s\,D_{s,g}(k),\quad w_s=\Big(\sum_{g'}D_{s,g'}(k_{g'})\Big)^{-1},
\label{eq:pool}
\end{equation}
where $w_s$ is the reciprocal of the modeled distortion of scene $s$ at the current levels. Each scene has equal weight in mean predicted PSNR. Linearizing the logarithm of each scene distortion gives the reciprocal weights for the next pass. For each scene, we initialize the weight from the sum of the minimum errors over the levels of each coding unit. For a fixed geometry option, we include its error in this sum, and in the complete codec the modeled distortion of a scene is $E_s$ of Eq.~\eqref{eq:scenedist}, which contains the error of the geometry option. The weights are then updated between allocation passes until the selected levels are unchanged or a fixed limit of passes is reached (10 in the complete codec), and the last pass is kept. In our experiments the complete codec needed two to four passes and never reached the limit. Candidates of equal modeled distortion are resolved in a fixed order: the first level of the candidate list, then the smaller used budget, then the first geometry option.

\subsection{Dynamic program}
For a budget $B'$ of the coding units in bits per Gaussian (Sec.~\ref{sec:allocation}), we model the joint distortion as the sum of the individual distortions. For fixed scene weights and geometry, we round each pooled rate up to a grid of $1/32$ bit per Gaussian. Let $r_g(k)$ be the integer cost corresponding to $R_g(k)$, let $b$ be this budget in grid units, and let $G$ be the number of coding units. We minimize
\begin{equation}
\min_{k_g\in\mathcal Q_g}\ \sum_{g=1}^{G}D_g(k_g)
\quad \text{subject to}\quad
\sum_{g=1}^{G}r_g(k_g)\le b .
\label{eq:allocateA}
\end{equation}
This is a multiple-choice knapsack problem~\cite{shoham1988efficient}. Define $F_g(j)$ as the least modeled distortion for the first $g$ coding units with a budget of at most $j$ grid units. Starting with $F_0(j)=0$ for $j\ge 0$ and assigning infinite cost to infeasible states, we compute
\begin{equation}
F_g(j)=\min_{k\in\mathcal Q_g}
\left[D_g(k)+F_{g-1}\big(j-r_g(k)\big)\right].
\label{eq:dp}
\end{equation}
Backtracking gives the levels for this pass. The exact minimum applies to the fixed additive model, not to the full rendering error or to the iterative weight updates. For fixed geometry and scene weights, the dynamic program minimizes the additive distortion on the chosen rate grid. In the complete codec, we compare geometry options before forming the allocation table. The additive model omits interactions among attributes in rasterization and alpha compositing. Table~\ref{tab:additive} compares the predicted and measured joint errors. The measured rate of an individual scene can differ from the calibration budget because the symbol distributions vary by scene.

\subsection{Position grid and importance score}
The encoder maps the positions to an integer grid with $p$ bits per axis, whose origin and step are set by the range of the retained positions on each axis. It orders the Gaussians by the 3D Hilbert index of their grid coordinates and codes the first-order differences of the ordered coordinates without loss. The first coordinate is stored as its own grid index, so the decoder recovers the coordinates by a cumulative sum. All other attributes use the same permutation. The grid precision is therefore the only source of position error.

Before position coding, the encoder can prune the model. We score each Gaussian by Eq.~\eqref{eq:score}. For fixed geometry and opacity, $\alpha_i T_i$ is the derivative of one rendered color channel with respect to the corresponding splat color at that view, so Eq.~\eqref{eq:score} sums squared blending weights. The sum runs over all training views with equal weight and follows the blending of the standard rasterizer, which skips a contribution with an effective opacity below $1/255$ and stops a pixel at a transmittance of $10^{-4}$. The views are rendered for this purpose at a quarter of the image width, and at no less than 480 pixels. Compressed 3DGS uses an unsquared color sensitivity~\cite{niedermayr2024compressed}, while PUP 3D-GS scores perturbations of position and scale~\cite{hanson2025pup}. The encoder retains the highest-scoring Gaussians and drops the others, which reduces the number of coded samples in all attributes.

\subsection{Allocation over importance tiers}
With whole attributes as coding units, every retained Gaussian receives the same precision, and the retained fraction is an encoder setting outside the allocation. The complete codec removes both restrictions. It sorts the Gaussians by the score of Eq.~\eqref{eq:score} and divides them into six \emph{importance tiers} that hold 10, 15, 20, 20, 20, and 15\% of the Gaussians, from the most to the least important. The 56 attributes other than the positions form seven \emph{groups}: the SH coefficients of degree 0 (3 values), degree 1 (9), degree 2 (15), and degree 3 (21), the scale (3), the rotation (4), and the opacity (1).

Each pair of a tier $t$ and a group $g$ is one coding unit with its own level $k_{t,g}$. The step of an attribute follows Eq.~\eqref{eq:step} with the standard deviation of that attribute inside the tier, and an SH group of degree 1 to 3 can be reduced to its mean. Pruning becomes part of the same decision: the allocation may delete the $m$ least important tiers, with $m$ from 0 to 3, which retains 100, 85, 65, or 45\% of the Gaussians. The position precision $p$ is a third decision.

The calibration measures these candidates in the same way as in Sec.~\ref{sec:measure}. For each calibration scene, each unit $(t,g)$, and each level, it records the NNC-coded bits of that unit, with the Gaussians in Hilbert order inside the tier, and the rendering error when only that unit is quantized. It also records the position bits and the rendering error of each \emph{geometry option} $(m,p)$, that is, of deleting $m$ tiers and placing the remaining Gaussians on the $p$-bit grid.

For a budget $B$, expressed in bits per Gaussian of the unpruned model, the allocation treats each geometry option in turn. It subtracts the position bits of the option from the budget, and the dynamic program of Sec.~\ref{sec:allocation} selects one level for every unit of the retained tiers. The modeled distortion of a scene is the error of the geometry option plus the sum of the errors of the selected units, and the scene weights of Eq.~\eqref{eq:pool} are iterated as before for each geometry option. Each weight is the reciprocal of this modeled distortion, with the error of the geometry option included. The first weights of an option use, for every unit, the smallest error over its levels, and after the first pass a modeled distortion is bounded below by $10^{-30}$. The first weights and the score of Eq.~\eqref{eq:option} require a positive modeled distortion; every error measured in the calibration is positive, and the smallest is \CalMinErr. The allocation keeps the geometry option with the highest predicted mean PSNR over the calibration scenes. With $o=(m,p)$ a geometry option, $\mathcal U(o)$ the units of its retained tiers, and $k_{t,g}(o)$ the levels that the dynamic program selects for it, the modeled distortion of scene $s$ and the selected option are
\begin{align}
E_s(o)&=D^{\mathrm{geo}}_{s}(o)+\sum_{(t,g)\in\,\mathcal U(o)}D_{s,t,g}\big(k_{t,g}(o)\big),\label{eq:scenedist}\\
o^{\star}&=\arg\max_{o}\ \frac1S\sum_{s=1}^{S}-10\log_{10}E_s(o).\label{eq:option}
\end{align} With six tiers and seven groups, an allocation table therefore holds the number of deleted tiers, the grid precision, and at most 42 levels.

\begin{table}[t]
\caption{Example allocation table for the complete codec at 60 bits per Gaussian. We built this table for the scene train from the other 12 scenes. Entries give the levels $k$ of Eq.~\eqref{eq:step} for scale and opacity and of Eq.~\eqref{eq:kltstep} for the SH groups and the rotation. A ``mean'' entry sends only the group mean. The table specifies deletion of two tiers and a \AllocGrid-bit position grid.}
\label{tab:alloc}
\centering\footnotesize
\setlength{\tabcolsep}{3.2pt}%
\begin{tabular}{@{}crccccccc@{}}
\toprule
Tier & Share & SH 0 & SH 1 & SH 2 & SH 3 & Scale & Rotation & Opacity \\
\midrule
1 & 10\% & 13 & 5 & 4 & 5 & 15 & 14 & 14 \\
2 & 15\% & 10 & 1 & 1 & 1 & 11 & 11 & 12 \\
3 & 20\% & 8 & 0 & 0 & 0 & 10 & 9 & 10 \\
4 & 20\% & 4 & mean & mean & mean & 8 & 7 & 9 \\
5 & 20\% & \multicolumn{7}{c}{deleted} \\
6 & 15\% & \multicolumn{7}{c}{deleted} \\
\bottomrule
\end{tabular}

\end{table}

Table~\ref{tab:alloc} shows one such allocation table. The levels fall from the most important tier to the least important one in every group, and they fall fastest for the SH coefficients of degree 1 to 3: the top tier receives levels 4 to 5, the fourth tier only the mean. Scale, rotation, and opacity keep fine steps in all retained tiers. Because an allocation table refers to tiers by rank and to steps by relative precision, it applies to a scene that was outside the calibration set.

\subsection{Transforms inside the tiers}
The values of one group are correlated across its attributes, for example across the three color channels and across the SH coefficients of one degree. For the four SH groups, the encoder therefore computes a Karhunen--Lo\`eve transform (KLT) of each group inside each tier. It removes the mean of each attribute, computes the covariance matrix $C$ of the $c$ attributes of the group over the Gaussians of the tier, and uses the eigenvectors of $C$, in order of decreasing eigenvalue, as the basis. With $V$ the matrix of these eigenvectors, $x$ the $c$ values of one Gaussian, and $\mu$ their means over the tier, the encoder codes the coefficients $y$ of Eq.~\eqref{eq:klt}, and the decoder returns $\hat x$ from the dequantized $\hat y$. All $c$ coefficient streams of the unit are quantized with one common step,
\begin{equation}
\delta_{t,g}(k)=\sqrt{\operatorname{tr}(C)/c}\;\,2^{1-k/2},
\label{eq:kltstep}
\end{equation}
which is Eq.~\eqref{eq:step} with the root-mean-square standard deviation of the group in place of $\sigma_g$. The basis and the means are transmitted as 32-bit floats. For the largest group, the basis is a $21\times 21$ matrix shared by all Gaussians in the tier.

A rotation is stored as a quaternion with four components. The encoder normalizes it to unit length, which does not change the rendered image because the renderer normalizes rotations as well. It then drops the component of largest magnitude, after changing the sign of the whole quaternion if necessary so that this component is positive; a quaternion and its negative describe the same rotation. The three remaining components are coded with one common step, set as in Eq.~\eqref{eq:kltstep} from their mean variance, and the index of the dropped component is coded without loss as a separate stream. With $d$ the index of the dropped component and $\hat q_l$, $l\neq d$, the three decoded components, the decoder restores
\begin{equation}
\hat q_d=\sqrt{\max\!\Big(0,\ 1-\sum_{l\neq d}\hat q_l^{\,2}\Big)} .
\label{eq:rot}
\end{equation} Scale and opacity are quantized directly, with the step of Eq.~\eqref{eq:step} and the standard deviation of the attribute inside the tier.

In the complete codec, the grid precision $p$ ranges from 14 to 18 bits, which gives 20 geometry options. The levels are $k=0,\dots,16$ for SH degree 0, rotation, and opacity, $k=2,\dots,18$ for scale, and $k=0,\dots,12$ or the mean for SH degrees 1 to 3. The transforms change the candidates but not the procedure: the calibration measures the coded bits and the rendering error of each transformed unit at each level, which gives 660 entries per scene for the coding units and 20 for the geometry options, 680 in total, and the same allocation selects the geometry option and the levels.

\subsection{Bitstream and reconstruction}
We use Neural Network Coding (NNC), ISO/IEC~15938-17, as a tensor coding tool~\cite{nnc2024,wiedemann2020deepcabac}, in its open-source implementation NNCodec~2.1.3 (commit 6274109)~\cite{becking2023nncodec}. Each coded attribute column or KLT component is a separate NNC tensor with dependent quantization enabled; the context models start afresh for every tensor. A rotation unit also has a stream for the index of the dropped component, and a mean-only unit transmits only its means. Dependent quantization is a tool of the NNC standard: two scalar quantizers are switched by a state machine that follows the previously coded values, as in trellis-coded quantization. It changes the reconstructed values slightly, so both the rate and the rendering error of a candidate are measured with it. We use it in the candidate trials and again when coding the selected levels. The dynamic program uses the measured costs. For the grid-position differences we use an integer step of one and disable dependent quantization. DeepCABAC provides context-adaptive arithmetic coding of the quantized symbols.

One file holds a model. It contains a short header with the number of tiers and the number of Gaussians in each tier, the minimum and the step of the position grid on each axis, the length of every stream, one byte per unit that identifies its coding variant (direct, KLT, KLT with the mean only, or three-component rotation), the means and the KLT bases, and the NNC streams. The budget of the allocation covers the streams, the means, the bases, the rotation index stream, and the minimum and step of the position grid; the remaining header fields are outside it. If all positions share one coordinate on an axis, the grid step of that axis is set to one. If the three decoded rotation components have a squared sum above one, the dropped component is set to zero. The decoder reads only this file. It recovers the coordinate sequence, dequantizes the units, inverts the transforms, adds the means, and writes a model for the standard 3DGS renderer, with the Gaussians in the coded order. In the complete codec this order is tier by tier, from the most important tier, and by Hilbert index inside each tier, so the number of Gaussians per tier in the header identifies the tier of every Gaussian.

\section{Evaluation protocol in detail}
\label{app:protocol}
\textbf{Scenes and metrics.} We evaluate the official 30,000-iteration 3DGS checkpoints~\cite{kerbl2023gaussians} of 13 scenes: nine Mip-NeRF 360 scenes~\cite{barron2022mipnerf360}, two Tanks and Temples scenes~\cite{knapitsch2017tanks}, and two Deep Blending scenes~\cite{hedman2018deep}. The checkpoints hold \NGmin{} to \NGmax{} million Gaussians and average \UncMB~MB per scene. Every eighth image of the name-sorted image list is held out for evaluation. PSNR and SSIM from the official 3DGS evaluation code and LPIPS (VGG) are computed against the held-out photographs and averaged over the test views and then over the scenes. The uncompressed checkpoints reach a mean PSNR of \UncPSNR~dB. We report the PSNR loss, which is the PSNR of the uncompressed checkpoint minus the PSNR of the decoded model on the same views. Images have the resolution of the official checkpoints.

\textbf{No test image in the encoder.} We measure candidate costs at training poses. For each scene, we use the camera poses of the training images at index $8n+4$ of the name-sorted image list, counted from zero, halfway between successive test indices $8n$; a last block of fewer than five images has no such view. These are 373 poses in total, against 378 test views. The calibration compares two renders of the trained model at each pose. The importance scores use the training cameras only. The test views of a scene never enter the coding of that scene. They are used to evaluate its decoded models; in Sec.~\ref{sec:holdout}, the test-view losses of other scenes are also read to choose the budget of a held-out scene, and the envelopes of the comparison configurations are formed on the test views (see Configurations below).

\textbf{Leave-one-scene-out allocation.} For the tiered configurations, we build the allocation table for each budget from the candidate measurements of the other 12 scenes. Nothing of the coded scene enters its allocation table. For comparison, we also build allocation tables using all 13 scenes.

\textbf{Sizes, curves, and BD-rate.} A size is given in decimal megabytes (1~MB $=10^6$ bytes). For the anchors and baselines it is the file written by the encoder. For our configurations it is the total length of the coded streams and of all side information. For the complete codec, we also wrote one file per scene, at the operating point nearest to 0.2~dB loss; decoded from the file alone, each of the 13 models is identical to the coded model, and the file is \OverMin{} to \OverMax{} bytes larger than the counted size. For each configuration we average size and PSNR loss over the 13 scenes at every operating point and keep the lower envelope of these mean points (a point must lower the loss by more than 0.0001~dB). Sizes at fixed PSNR losses are read from the envelope by linear interpolation in log size. The per-scene comparison applies the same rule to each scene's own points. As a reproducibility check, all \RecheckRows{} operating points of (d) and (e), with both the leave-one-scene-out and all-scene allocation tables, were coded and evaluated a second time, and every stored value was reproduced exactly. The BD-rate of a configuration against a reference is $100\,[\exp(\overline{\Delta\ln R})-1]$ in percent, where $\overline{\Delta\ln R}$ is the mean difference in log size between the two piecewise-linear curves over the loss interval that both mean curves cover.

\textbf{Configurations.} The configurations and their settings are listed below; Table~\ref{tab:configs} gives their results.
(a)~The measured allocation and NNC applied to all 59 attributes, at 14 budgets from 40 to 280 bits per Gaussian.
(b)~Positions on the Hilbert-ordered grid with 16 or 18 bits per axis; the other 56 attributes take their levels from five allocation tables of (a).
(c)~Pruning added to (b), with retained fractions of 0.7, 0.5, and 0.35, which gives 40 operating points together with those of (b).
(c$'$)~A control for (c) that replaces the measured allocation by one common level for the 56 non-position attributes.
(d)~Allocation over importance tiers (Sec.~\ref{sec:tiers}) with scalar quantization of the stored attributes, at 17 budgets from 20 to 200 bits per Gaussian with a 16-bit grid; for the 10 budgets of 60 bits and above, the same allocation is also coded with an 18-bit grid.
(e)~The complete codec, MERIT-GS, which adds the transforms of Sec.~\ref{sec:transform} and lets the allocation choose the grid precision, at 19 budgets from 15 to 200 bits per Gaussian.
The allocation tables of (a), which (b) and (c) also use, are built from the training-pose measurements of all 13 scenes, the coded scene included; (c$'$) uses one common level and no allocation table. The envelopes of (b), (c), and (c$'$) are formed over their settings on the evaluation views, and those of (d) and of the control (e$^{\circ}$) of Appendix~\ref{app:results} over their two grid series. This selection reads the test views and applies only to these comparison configurations; (e) has one operating point per budget. For configuration (d), the size is the total length of the coded streams and of the side information.

\textbf{Anchors.} MPEG's exploration of Gaussian splat coding uses G-PCC Gaussian splat software as an anchor~\cite{bang2026mpeg}. We use its release v3.0 and the release candidate v4.0-rc1, at the tags \texttt{release-v3.0} and \texttt{release-v4.0-rc1} of the public repository~\cite{tmc13gs}, each at its four rate points on the same 13 checkpoints. The checkpoint file is the encoder input, the size is the bitstream file, and quality is measured on the model written by the decoder. On the mean curves, the rate points of v4.0-rc1 lie at 0.468, 0.106, 0.024, and 0.009~dB. Because neither release has a point near 0.2~dB, we add measured points with an attribute quantization between those of the two smallest rate points, fixed before the results were seen: two for v4.0-rc1, at 0.279~dB and 0.192~dB, and one for v3.0, at 0.26~dB. The 13 scenes are not the MPEG test content, so the comparison measures coding performance for a given trained representation.

\textbf{Baselines.} We run two published post-training coders on the same checkpoints and views with their released code: MesonGS~\cite{xie2024mesongs} (commit e491557a) without its fine-tuning stage, and FlexGaussian~\cite{tian2025flexgaussian} (commit 16f76447). MesonGS++~\cite{xie2026mesongsplus} is not among the baselines: its released code requires a compiled module that is absent from the release. We fixed their parameter grids using a pilot on the training views of the \emph{train} scene and measured the file written by each encoder and the model decoded from it. We replaced the FlexGaussian test-view search with six fixed settings and retained its default bit depths; the mildest of the six, without pruning and without SH reduction, lies outside the search space of the method. For MesonGS we set one block count per setting instead of its per-scene values; these are therefore results of the released code under our fixed grids, not of every operating mode of the two methods. Table~\ref{tab:baselines} lists the settings, which are the same for all 13 scenes. As methods of other classes, we ran Compressed 3DGS~\cite{niedermayr2024compressed}, which fine-tunes the model on the training images, and HAC++~\cite{chen2025hacpp}, which trains its own representation from the images.

\begin{table}[t]
\caption{Fixed settings of the two post-training baselines, the same for all 13 scenes. MesonGS runs with its training stage off and 8-bit quantization. FlexGaussian runs with bit depths of 8 (DC), 4 (other SH), 4 (opacity), 8 (scale), and 8 (rotation), and 1000 segments. $^{*}$Outside the search space of the method.}
\label{tab:baselines}
\centering\footnotesize
\begin{tabular}{@{}lcccc@{}}
\toprule
MesonGS & Pruned fraction & SH codebook & Blocks & Octree depth \\
\midrule
Setting 1 & 0.00 & 16384 & 256 & 21 \\
Setting 2 & 0.00 & 8192 & 128 & 20 \\
Setting 3 & 0.10 & 8192 & 128 & 20 \\
Setting 4 & 0.10 & 4096 & 66 & 20 \\
\midrule
FlexGaussian & Pruning rate & SH rate & & \\
\midrule
Setting 1$^{*}$ & 0.0 & 0.0 & & \\
Setting 2 & 0.2 & 0.3 & & \\
Setting 3 & 0.1 & 0.5 & & \\
Setting 4 & 0.3 & 0.3 & & \\
Setting 5 & 0.1 & 0.6 & & \\
Setting 6 & 0.2 & 0.5 & & \\
\bottomrule
\end{tabular}

\end{table}

\textbf{Visual comparison.} Figure~\ref{fig:visual} shows decoded images. The scenes, the view, the crops, and the anchor points were all fixed by rule before rendering: the scenes are the three on which the MERIT-GS file at its point nearest to 0.2~dB and the anchor point nearest in size differ least in size (\VisScenes; within \VisSizeDiff\%), the view is the first test view, and the crops are the two regions of the ground-truth image with the highest gradient energy. At nearly equal size, MERIT-GS loses \VisLossMin{} to \VisLossMax~dB over the test views of these scenes, and the anchor loses \VisAncLossMin{} to \VisAncLossMax~dB. The anchor points of similar quality, with losses of \VisQLossMin{} to \VisQLossMax~dB, have \VisQRatioMin{} to \VisQRatioMax{} times the size of the MERIT-GS file. In the crops, all three decoded images differ from the photograph mainly by the blur of the trained 3DGS model itself, and the differences among the coders are small in comparison. These observations hold for the displayed crops, at operating points that are all within about one decibel of the uncompressed model. The bars of the figure give the measured file sizes of the shown points. The PSNR of a single view can deviate from the scene mean: on the shown view of \emph{\VisViewWorstScene}, the anchor of equal size is \VisViewWorst~dB above MERIT-GS, although its mean over the test views of that scene is about \VisViewWorstMeanR~dB below.

\section{Additional results}
\label{app:results}
\subsection{Rate--distortion details}
At a PSNR loss of 0.2~dB, the complete codec (e) is \GainRcE\% smaller than release v4.0-rc1 and \RatioUnc{} times smaller than the uncompressed checkpoints. The BD-rates of the table are taken over the common loss intervals, \ELoRc{} to \EHiRc~dB for v4.0-rc1 and \ELoVthree{} to \EHiVthree~dB for v3.0; with shape-preserving piecewise cubic interpolation, the value relative to v4.0-rc1 is \BDERcPchip\%.

The gain holds on individual scenes (Fig.~\ref{fig:ratio}). At 0.2~dB on each scene's own curve, (e) is smaller than v4.0-rc1 on all \ECompRc{} scenes on which both curves reach this loss. The size ratio has a median of \ERatioMed{} and ranges from \ERatioMin{} on \emph{\ERatioMinScene} to \ERatioMax{} on \emph{\ERatioMaxScene}. The measured points of v4.0-rc1 on \emph{\ENotComp} do not include 0.2~dB. Relative to v3.0, (e) is smaller on all 13 scenes, with a median ratio of \ERatioMedVthree.

The other metrics agree with PSNR (Table~\ref{tab:datasets}). At a matched PSNR loss of about 0.19~dB for both, where (e) averages \EPtMB~MB and the added point of v4.0-rc1 averages \RPtMB~MB, the mean SSIM and the mean LPIPS of the two coders differ by 0.001.

\begin{table*}[t]
\caption{Mean coded size and quality per dataset on the test views. For MERIT-GS, the complete codec (e), $B$ is the budget in bits per Gaussian of the unpruned model, with the leave-one-scene-out allocation table. For G-PCC GS v4.0-rc1, R1 and R2 are its two smallest rate points and ``added'' is the added point nearer to R2.}
\label{tab:datasets}
\centering\footnotesize
\setlength{\tabcolsep}{3.2pt}%
\begin{tabular}{@{}lrrrrrrrrrrrr@{}}
\toprule
 & \multicolumn{4}{c}{Mip-NeRF 360 (9 scenes)} & \multicolumn{4}{c}{Tanks and Temples (2 scenes)} & \multicolumn{4}{c}{Deep Blending (2 scenes)} \\
\cmidrule(lr){2-5}\cmidrule(lr){6-9}\cmidrule(lr){10-13}
Method & MB & PSNR & SSIM & LPIPS & MB & PSNR & SSIM & LPIPS & MB & PSNR & SSIM & LPIPS \\
\midrule
Uncompressed & 834 & 27.35 & 0.814 & 0.217 & 442 & 23.39 & 0.842 & 0.183 & 738 & 29.52 & 0.903 & 0.242 \\
G-PCC GS v4.0-rc1, R1 & 31.5 & 26.78 & 0.797 & 0.239 & 15.9 & 23.11 & 0.830 & 0.198 & 27.2 & 29.29 & 0.898 & 0.251 \\
G-PCC GS v4.0-rc1, added & 40.8 & 27.11 & 0.807 & 0.227 & 20.7 & 23.27 & 0.837 & 0.189 & 34.4 & 29.46 & 0.901 & 0.246 \\
G-PCC GS v4.0-rc1, R2 & 47.6 & 27.21 & 0.810 & 0.224 & 24.2 & 23.33 & 0.839 & 0.187 & 39.8 & 29.51 & 0.902 & 0.244 \\
\midrule
MERIT-GS, $B=40$ & 16.1 & 26.64 & 0.796 & 0.237 & 8.8 & 22.96 & 0.825 & 0.202 & 16.2 & 29.27 & 0.898 & 0.250 \\
MERIT-GS, $B=60$ & 24.2 & 27.11 & 0.806 & 0.226 & 13.1 & 23.29 & 0.836 & 0.190 & 24.4 & 29.47 & 0.901 & 0.245 \\
MERIT-GS, $B=80$ & 32.4 & 27.27 & 0.811 & 0.220 & 17.5 & 23.35 & 0.839 & 0.186 & 32.8 & 29.51 & 0.903 & 0.243 \\
\bottomrule
\end{tabular}

\end{table*}
Since the pilot for the baseline grids used training views of \emph{train}, we recomputed the BD-rates of MERIT-GS relative to FlexGaussian and MesonGS (Table~\ref{tab:other}) without that scene: they are \BDEFlexNoTrain\% and \BDEMesonNoTrain\% on the other 12 scenes.

\subsection{All configurations}
\begin{table}[t]
\caption{All configurations: mean-curve size at fixed PSNR loss, BD-rate relative to G-PCC GS releases v3.0 and v4.0-rc1 over the common loss interval of each pair of curves, and number of scenes with a smaller size at 0.2~dB on individual scene curves (of 13 for v3.0, of 12 for rc1). (e) is MERIT-GS. (d) and (e) use the leave-one-scene-out allocation table. The first row is the size of the uncompressed checkpoints, at zero loss. All sizes of (a) to (e) are the total length of the coded streams and of all side information; the files of (e) are about 200 bytes larger. $\le$: the smallest measured point of the anchor already has a lower loss. A dash indicates no value in the measured range.}
\label{tab:configs}
\centering\footnotesize
\setlength{\tabcolsep}{2.4pt}%
\begin{tabular}{@{}lrrrr@{\hspace{5pt}}rr@{\hspace{5pt}}c@{}}
\toprule
 & \multicolumn{4}{c}{Size [MB] at loss [dB]} & \multicolumn{2}{c}{BD-rate [\%]} & Smaller \\
\cmidrule(lr){2-5}\cmidrule(lr){6-7}
Configuration & 0.1 & 0.2 & 0.3 & 0.5 & v3.0 & rc1 & v3.0/rc1 \\
\midrule
Uncompressed 3DGS~\cite{kerbl2023gaussians} & \multicolumn{4}{c}{759} & -- & -- & -- \\
G-PCC GS v3.0~\cite{tmc13gs} & 72.9 & 60.3 & 54.3 & 46.7 & -- & -- & -- \\
G-PCC GS v4.0-rc1~\cite{tmc13gs} & 44.0 & 36.4 & 32.6 & $\le$28.4 & -- & -- & -- \\
FlexGaussian~\cite{tian2025flexgaussian} & -- & -- & 74.5 & 61.7 & -- & -- & -- \\
\midrule
(a) allocation + NNC & 82.9 & 71.8 & 65.6 & 57.8 & $+20.5$ & $+94.6$ & 1/0 \\
(b) + grid positions & 69.5 & 56.2 & 49.1 & 42.9 & $-8.2$ & $+51.9$ & 9/0 \\
(c$'$) (c), common level & 77.5 & 66.8 & 53.7 & 46.6 & $+2.8$ & $+69.3$ & 7/0 \\
(c) + pruning & 50.6 & 41.1 & 36.1 & 25.6 & $-39.1$ & $+5.1$ & 13/7 \\
(d) + importance tiers & 32.4 & 27.5 & 25.2 & 21.3 & $-53.8$ & $-24.2$ & 13/12 \\
\midrule
(e) MERIT-GS & 26.2 & 22.2 & 20.0 & 17.4 & $-63.1$ & $-39.2$ & 13/12 \\
\bottomrule
\end{tabular}

\end{table}
\begin{figure}[t]
\centering
\includegraphics[width=\columnwidth]{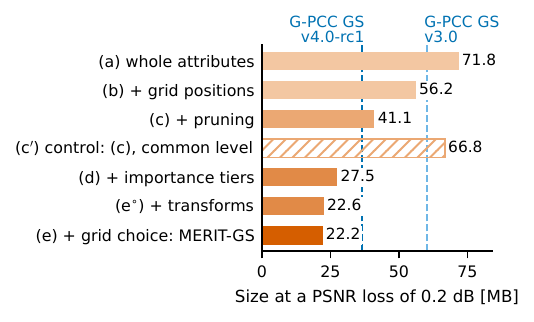}
\caption{The configurations of Table~\ref{tab:chain} as a chain: mean size of the 13 scenes at a PSNR loss of 0.2~dB. Solid bars show successive configurations. The hatched bar (c$'$) is the control for (c), with one common level in place of the measured levels. Dashed lines: the two G-PCC GS anchors~\cite{tmc13gs}.}
\label{fig:chain}
\end{figure}
Table~\ref{tab:chain}, Fig.~\ref{fig:chain}, and Fig.~\ref{fig:rd}b follow the size at 0.2~dB through the configurations. The allocation over whole attributes with NNC (a) is larger than both anchor releases. Grid positions and pruning bring the codec close to v4.0-rc1: (c) has a BD-rate of \BDCRc\% relative to it and is smaller on \CSmallerRc{} of 12 scenes (Table~\ref{tab:configs}). The gain over the anchor comes with two changes: the allocation over importance tiers, which includes the pruning, and the transform coding inside the tiers. The free choice of the grid adds little to it, as shown below. The row of the tiers in Table~\ref{tab:chain} compares complete configurations, since (d) also moves the pruning into the allocation. A control, (e$^{\circ}$), holds the grid fixed: it is (e) with the position grid forced as in (d), that is, 16 bits at every budget and also 18 bits at the \EoNEighteen{} budgets of 60 and more. Its leave-one-scene-out allocation tables are computed as for (e), with the grid fixed at 16 bits; the 18-bit points reuse their levels, as in (d). It is coded at the \EoNBudgets{} budgets of (e), and (d) at \DNBudgets{} of them (all except 15 and 55). With the grid held fixed in this way, the configuration with the transforms has a BD-rate of \BDEoD\% relative to (d), and the free choice of the grid among 14 to 18 bits gives a further \BDEEo\%. Each of these two values is over the whole common loss interval of its pair, which ends at 4.1 and at 5.1~dB. The gain of the grid choice lies at the two lowest budgets, where the allocation selects 14- and 15-bit grids: its BD-rate is $-12.3$\% over losses above 2~dB and within 0.4\% of zero over losses up to 1~dB, and relative to v4.0-rc1 the BD-rate of (e$^{\circ}$) is $-38.9$\%, against \BDERc\% for (e). Per scene, the effect of the grid choice is mixed: at each of the four losses, (e) is smaller than (e$^{\circ}$) on 6 or 7 of the 13 scenes. The sizes of (d) and (e) are both counted from the coded streams and their side information; the container of (e) adds about 200 bytes to such a count.

Control (c$'$) keeps the pruning, positions, and NNC of (c) and uses one common relative level for the 56 non-position attributes. Selecting a level for each attribute from the measurements saves \GainCPC\% in size.

\subsection{Allocation and entropy coding of the SH coefficients}
\begin{figure*}[t]
\centering
\includegraphics[width=0.88\textwidth]{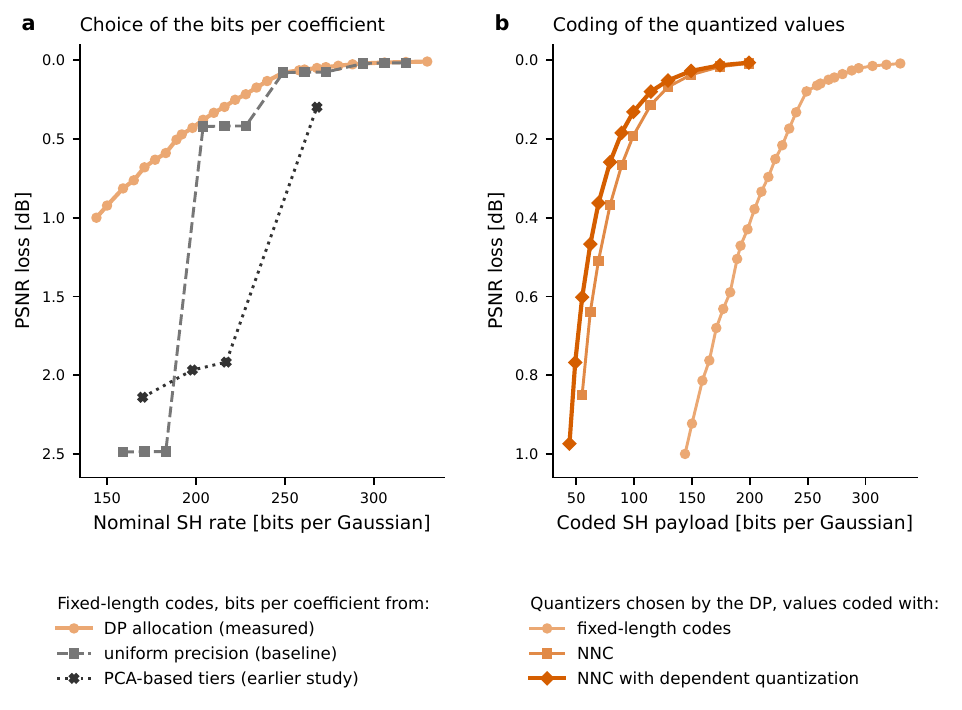}
\caption{SH-only study on 13 scenes; all other attributes are uncompressed and the loss axis is inverted. (a)~Fixed-length codes at nominal rates, with the bits per coefficient chosen by the dynamic program (DP) from measured errors, by uniform precision, or by the PCA-based tiers of an earlier study~\cite{pcsj2026}. (b)~Quantizers chosen by the DP in all three curves; the quantized values are coded with fixed-length codes, with NNC~\cite{nnc2024}, or with NNC using its dependent quantization tool. The NNC rates are measured bitstream lengths.}
\label{fig:sh}
\end{figure*}

An SH-only experiment shows where the allocation helps, with the other attributes left uncompressed (Fig.~\ref{fig:sh}). Its first part uses a uniform quantizer over the range of each coefficient with fixed-length codes, so the rate is the nominal number of SH bits per Gaussian. The dynamic program selects one bit depth per coefficient. We compare it with uniform precision, which uses 8, 12, or 16 bits for the three degree-0 coefficients and 3 to 6 bits for the 45 others, and with the SH bit tiers of an earlier PCA-based quantization study~\cite{pcsj2026}, which were designed by hand from a principal component analysis of the coefficients. All three use the same quantizer and evaluation.

\begin{table}[t]
\caption{SH-only study, 13-scene means. (a)~PSNR loss with fixed-length codes at nominal SH rates in bits per Gaussian, for three ways of choosing the bits per coefficient; a dash means that the method has no setting at that rate. (b)~Reduction of the SH payload relative to 32-bit floats at three PSNR losses, with the quantizers chosen by the dynamic program (DP) and three ways of coding the quantized values.}
\label{tab:sh}
\centering\footnotesize
\setlength{\tabcolsep}{5pt}%
\begin{tabular}{@{}rccc@{}}
\toprule
\multicolumn{4}{@{}l}{(a) PSNR loss [dB], fixed-length codes} \\
SH rate [bits] & DP allocation & Uniform & PCA-based tiers \\
\midrule
159 & 0.81 & 2.49 & -- \\
198 & 0.43 & -- & 1.97 \\
204 & 0.38 & 0.42 & -- \\
249 & 0.08 & 0.08 & -- \\
268 & 0.05 & -- & 0.30 \\
\midrule
\multicolumn{4}{@{}l}{(b) SH payload reduction against 32-bit floats, DP quantizers} \\
Coding of the values & 0.1~dB & 0.2~dB & 0.5~dB \\
\midrule
\multicolumn{1}{@{}l}{Fixed-length} & 6.3$\times$ & 6.7$\times$ & 8.1$\times$ \\
\multicolumn{1}{@{}l}{NNC} & 12.9$\times$ & 15.7$\times$ & 22.0$\times$ \\
\multicolumn{1}{@{}l}{NNC, dep.\ quant.} & 14.2$\times$ & 17.7$\times$ & 25.4$\times$ \\
\bottomrule
\end{tabular}

\end{table}
Table~\ref{tab:sh}a gives the losses at five rates. At every tested rate that the two allocations share, the measured allocation matches or improves the 13-scene mean PSNR of uniform precision, and above 249 bits the difference stays within about \SHHighDiff~dB. The gain is therefore concentrated below about 200 bits per Gaussian, where assigning three bits to every higher-order coefficient produces the largest loss. At the two rates at which both were run, the PCA-based tiers lose more than the measured allocation; Fig.~\ref{fig:sh}a shows all four settings of the PCA-based tiers.

Entropy coding roughly doubles the reduction of the SH payload (Fig.~\ref{fig:sh}b, Table~\ref{tab:sh}b). In all three curves of this panel the dynamic program selects the quantizers; the curves differ in the coding that follows. With dependent quantization the reconstruction changes as well, and each curve shows its own measured rate and loss. Dependent quantization adds to the reduction at every loss.

Joint distortion generally exceeds the additive prediction. The prediction is the sum of the errors measured for the selected units one at a time; for the complete codec, it also includes the error of the geometry option, as in Eq.~\eqref{eq:scenedist}. We divide the error measured with all selected units quantized together by the error that the additive model predicts, both on the calibration views (Table~\ref{tab:additive}). The median ratio is above one in all three tested configurations, and for the complete codec the measured error exceeds the prediction in \AddEAbove{} of its 247 cases. The gap is largest at the low budgets. Above 100 bits per Gaussian the median ratio is one, with single cases on both sides of it. Over all budgets of the complete codec, the measured joint error is about a fifth above the additive prediction at the median, which is one reason why the budget for a quality target must be chosen with care.

\begin{table}[t]
\caption{Check of the additive distortion model: error measured with all selected units quantized together, divided by the additive prediction, on the calibration views. For (e), each case is one scene at one budget with the leave-one-scene-out allocation table; budgets in bits per Gaussian.}
\label{tab:additive}
\centering\footnotesize
\setlength{\tabcolsep}{4pt}%
\begin{tabular}{@{}lrrr@{}}
\toprule
Configuration & Cases & Median & Range \\
\midrule
SH only, all budgets & 364 & 1.12 & 0.91--3.39 \\
(a), point nearest 0.2~dB & 13 & 1.16 & 1.00--1.30 \\
\midrule
(e), all budgets & 247 & 1.20 & 0.93--1.91 \\
\quad budgets 15 to 30 & 52 & 1.39 & 0.93--1.91 \\
\quad budgets 35 to 60 & 78 & 1.27 & 1.05--1.75 \\
\quad budgets 70 to 100 & 52 & 1.17 & 1.04--1.39 \\
\quad budgets above 100 & 65 & 1.00 & 0.94--1.26 \\
\bottomrule
\end{tabular}

\end{table}

\subsection{Choosing the budget for a new scene}
The curves above show what the codec reaches when the operating point is read from each curve. An encoder that must meet a quality target on a new scene has to choose its budget in advance. We select the budget on the other 12 scenes before coding the held-out scene. For each of the 19 budgets, we use the allocation table built without the held-out scene to code the other 12 scenes. For a target loss, we take the budget with the smallest mean size on those 12 scenes among the budgets whose mean loss on them meets the target, and we code the held-out scene at this budget. The losses of the 12 other scenes are measured on their own test views, and we do not rebuild the allocation tables within the 12 scenes. No image of the held-out scene enters the candidate measurements, the allocation tables, or the budget choice; the choice reads \HoldNRows{} coded and evaluated operating points in total.

\begin{figure}[t]
\centering
\includegraphics[width=\columnwidth]{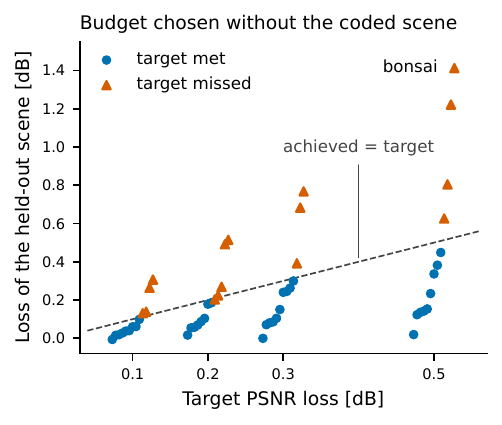}
\caption{PSNR loss that each held-out scene reaches when the budget of the complete codec is chosen on the other 12 scenes (outer leave-one-scene-out). Marks above the dashed line miss the target.}
\label{fig:holdout}
\end{figure}
On average the rule meets the target: for 0.2~dB, the achieved means are \HoldMB~MB and \HoldLoss~dB (Table~\ref{tab:holdout}), close to the \SETwo~MB read from the mean curve. On individual scenes it often does not: the target is met on \HoldMet{} of 13 scenes, \HoldOver{} scenes exceed 0.3~dB, and the largest loss is \HoldWorst~dB on \emph{\HoldWorstScene} (Fig.~\ref{fig:holdout}). The largest misses are on the indoor scenes \emph{bonsai} and \emph{kitchen}: the rule selects \HoldBudgetBonsai{} bits per Gaussian for them, while their own curves reach 0.2~dB only near 80 bits. At this target, all \HoldFoldsSame{} folds select the same budget, \HoldBudgetTwo{} bits per Gaussian. A single budget for all scenes is thus adequate for a mean quality but not for a per-scene guarantee.

\subsection{Composition of the coded file}
\begin{figure}[t]
\centering
\includegraphics[width=\columnwidth]{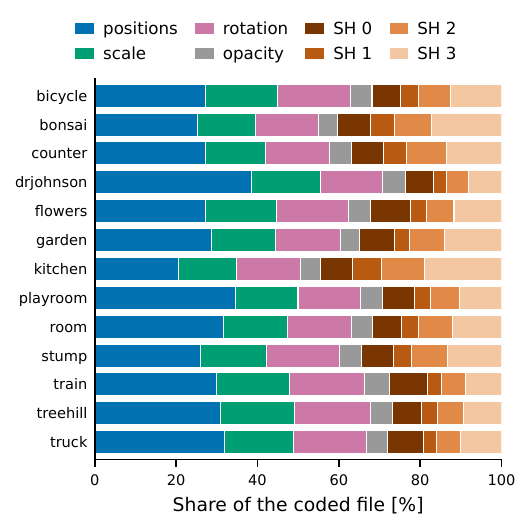}
\caption{Share of the coded file per attribute group for the complete codec (e), one file per scene at the operating point nearest to 0.2~dB loss. The bytes of each stream and of its side information are summed per group and divided by the file size. SH~0 to SH~3 are the SH coefficients of degree 0 to 3.}
\label{fig:bytes}
\end{figure}

Figure~\ref{fig:bytes} divides the file of each scene at its point nearest to 0.2~dB. The positions are the largest part on every scene, with \SharePos\% of the file on average, although they are coded without loss on the grid. Rotation and scale follow, and the 48 SH coefficients, which make up most of an uncompressed model, take about a third. After the allocation, most of the remaining bits therefore describe geometry: positions, scales, and rotations hold about three fifths of the file.

\subsection{Complexity}
Table~\ref{tab:time} summarizes the time per scene. Times are medians of three runs on one workstation (Intel Core Ultra~9 285K, 128~GB, NVIDIA RTX~5080), measured with no other compute job running; the training of HAC++ is a single run. Computing the importance scores takes \TEImpMin{} to \TEImpMax~s per scene on the GPU, and \TEImpProcMin{} to \TEImpProcMax~s for the whole process with its start and the loading of the model; the MERIT-GS encoding times of Table~\ref{tab:time} include this whole process. For the complete codec (e) at each scene's point nearest to 0.2~dB, CPU encoding with six processes takes a median of \TEEncMed~s over the 13 scenes (\TEEncMin{} to \TEEncMax~s), and decoding in one process takes \TEDecMed~s (\TEDecMin{} to \TEDecMax~s). In all \TERuns{} timed runs, the model decoded from the file was identical to the coded model. On \emph{bicycle}, \emph{room}, and \emph{train}, the single-threaded v4.0-rc1 anchor decodes in \TAncMin{} to \TAncMax~s on the same workstation, \TERatioMin{} to \TERatioMax{} times longer than (e). The MERIT-GS encoding times of Table~\ref{tab:time} are those of the whole process; the CPU encoding alone is the median given above. Configuration (c), at its own settings, takes a median of \TEncMed~s to encode and \TDecMed~s to decode. Measuring the candidates of the complete codec takes \CalCodScene{} codings and \CalRenScene{} renders of the calibration views per scene, that is, \CalCodTotal{} codings and \CalRenTotal{} renders for the 13 scenes. This is done once, and it replaces the per-scene allocation search at encoding time.

\section*{Acknowledgment}
LLMs were used to edit the text (grammar correction and rephrasing), to format the tables, and to check the consistency of the equations and reported numbers. LLMs were also used to help write the scripts that collect the experimental results and generate the plots.

\bibliographystyle{IEEEtran}
\bibliography{refs}
\end{document}